\documentclass[11pt,a4paper]{article}

\usepackage[a4paper,margin=2.35cm,bottom=1.85cm]{geometry}
\usepackage[T1]{fontenc}
\usepackage[utf8]{inputenc}
\usepackage{lmodern}
\usepackage{textcomp}
\usepackage{microtype}
\usepackage{xcolor}
\usepackage{graphicx}
\usepackage{booktabs}
\usepackage{array}
\usepackage{longtable}
\usepackage{tabularx}
\usepackage{enumitem}
\usepackage{amsmath}
\usepackage{siunitx}
\ifdefined\qtyrange\else\fi
\usepackage{hyperref}
\usepackage{titlesec}
\usepackage[numbers,sort&compress]{natbib}

\definecolor{TUBlue}{RGB}{0,102,153}
\definecolor{LightBlue}{RGB}{232,244,250}
\definecolor{LightGray}{RGB}{246,246,246}
\definecolor{DarkGray}{RGB}{80,80,80}
\definecolor{MarkerRed}{RGB}{190,30,45}

\hypersetup{
    colorlinks=true,
    linkcolor=TUBlue,
    urlcolor=TUBlue,
    citecolor=TUBlue,
    pdftitle={The Analyst | XPS: a program for the analysis of X-ray photoelectron spectra by people and AI agents},pdfauthor={M. Valtiner, Institute of Applied Physics, TU Wien}}
\titleformat{\section}
  {\Large\bfseries\color{TUBlue}}
  {\thesection}{0.8em}{}
\titleformat{\subsection}
  {\large\bfseries\color{DarkGray}}
  {\thesubsection}{0.8em}{}

\setlist[itemize]{leftmargin=1.5em,itemsep=0.2em,topsep=0.3em}
\setlist[enumerate]{leftmargin=1.7em,itemsep=0.2em,topsep=0.3em}

\newcommand{\code}[1]{\texttt{\detokenize{#1}}}
\newcommand*{\doi}[1]{\href{https://doi.org/#1}{doi:\nolinkurl{#1}}}

\title{
The Analyst \textbar{} XPS\\
\large A program for the analysis of X-ray photoelectron spectra by people and AI agents}
\author{M.~Valtiner, Institute of Applied Physics, TU Wien\\[0.2em]{\small ORCID \href{https://orcid.org/0000-0001-5410-1067}{0000-0001-5410-1067}}}
\date{December 2026 \textperiodcentered\ \doi{10.5281/zenodo.25711936}\\[0.3em]{\small To cite this paper or the program, cite this record (\S\ref{sec:cite}).}}

\usepackage{xcolor}

\usepackage{needspace}
\begin{document}
\maketitle

\begin{abstract}
The Analyst \textbar{} XPS is an open-source program for the analysis of X-ray photoelectron spectra that people and AI agents use side by side: the browser window and the agent's interface (Model Context Protocol, MCP) run the same code for the main steps of an analysis. It is built around four commitments: the data of a project are organised, versioned and traceable to their raw files; an analysis can carry the records that the ISO reporting standards for surface chemical analysis ask for, when the work requires it; the result leaves the program as a complete, self-describing package; and an agent can take an analysis from loading a file to the finished package, while exporting datasets, placing images and changing settings stay in the window. The program is made by and for practising surface scientists. It follows the view that programs for science should be built for people and AI agents together. This paper describes version 1.1.0, published with its source code on Zenodo; the program reads PHI and VAMAS files, SPECS Prodigy exports and plain-text spectra.
\end{abstract}

\section{\texorpdfstring{Introduction}{Introduction}}
\label{sec:problem}
Peak fitting is the seemingly easy part of an X-ray photoelectron spectroscopy (XPS) analysis. In a study of 409 publications with XPS data from three journals, experienced analysts found major errors in about \SI{40}{\percent} of those with fitted spectra~\cite{major2020errors}; guides to good practice have been published~\cite{baer2019guide,major2020fitting}. Following them takes time, and part of this work can be automated, for example filling in the records that the ISO standards ask for. Other hard parts lie around the fit:

\begin{itemize}
\item \textbf{Provenance.} Six months later, which raw file, which energy calibration, which background window, which constraints and which sensitivity factors produced the at.\% in a figure? In most workflows that knowledge lives in the analyst's memory and in file names.
\item \textbf{Reporting.} ISO~19830 (peak fitting), ISO~16243 (XPS data) and the two parts of ISO~20579 (specimen handling and preparation) say what a reader needs to reproduce an analysis. Collecting that information by hand is tedious, so it is usually incomplete.
\item \textbf{Hand-over.} A thesis, a paper or a data deposit needs the analysis in a form someone else can open, check and continue; a screenshot and a spreadsheet are not enough.
\item \textbf{Automation.} Large series (depth profiles, angle series, many samples) and AI assistants both need a programmatic interface. An assistant that is not tied to the program's own numbers can invent binding energies and sensitivity factors.
\end{itemize}

These four points have one thing in common: they are hard to keep track of by hand. We therefore develop The Analyst \textbar{} XPS, a program that keeps these records while the analysis is done. It follows one design rule: \textbf{the report states where its values come from (computed, read from the file, taken from a table, entered by the user or passed on by an agent), and a fit started by an agent runs through the same code as a fit started in the window.}

The program keeps raw files, analyses and the user's papers in one data folder with an ordered structure, similar to the tree inside an HDF5 file. The window leads through the analysis in steps, from loading and calibration to quantification and the report. Several analyses can stay open, and the user switches between them in the top bar. The ISO checklist shows what is still missing.

Programs for science should be built for people and AI agents together. Through MCP (\S\ref{sec:mcp}), an agent can reach these raw files, analyses and papers, and the program's reference data. It can take over repetitive steps; the scientist sets the question, judges the fits and answers for the result. This works only if both use the same code, so that a number means the same whoever asked for it.

\textbf{What the program adds.} Established programs for XPS data processing~\cite{fairley2021} cover the core steps of an analysis: energy calibration, background subtraction, peak fitting and quantification. KherveFitting~\cite{kherve2026} is a recent open-source program that fits XPS spectra with several background methods and peak models. The Analyst does not replace these programs; its line shapes (\S\ref{sec:analysis}) and file formats (\S\ref{sec:limits}) are limited, and it was not compared with other programs feature by feature. It adds a frame around these steps (Table~\ref{tab:overview}): one data folder for raw files, analyses and fit models, and an AI agent that works on the same record as the person at the window. Recipes, sensitivity factors and acquisition values come back with their source.

\begin{table}[tb]
\small\raggedright
\caption{What The Analyst adds to the core steps of an analysis, and who reaches it: the person at the window, an AI agent through MCP, or both.}
\label{tab:overview}
\begin{tabular}{@{}>{\raggedright\arraybackslash}p{0.17\textwidth}>{\raggedright\arraybackslash}p{0.46\textwidth}>{\raggedright\arraybackslash}p{0.2\textwidth}>{\raggedright\arraybackslash}p{0.085\textwidth}@{}}
\toprule
\textbf{Capability} & \textbf{What the program does and records} & \textbf{Reached by} & \textbf{Section} \\
\midrule
Versioned data record & Stores each raw file once, under its SHA-256 checksum, and each saved analysis as a numbered version; earlier versions stay as saved. & both; adding raw files: window & \S\ref{sec:data} \\\addlinespace
Fit-model library & Saves a peak set with its ties, window and background as a model that cannot be changed, with its checksum, its origin and a list of its uses. & both; sharing: window & \S\ref{sec:data} \\\addlinespace
Literature library & Lists the papers the program cites, with their DOIs where confirmed, and the user's own papers. PDFs that the user adds stay in the data folder and are never part of a package. & both; PDF reader: window & \S\ref{sec:data} \\\addlinespace
Reference data and the user's own SESSA & Names the source of recipes, peak positions and sensitivity factors. Reads the user's own copy of NIST's Simulation of Electron Spectra for Surface Analysis (SESSA) and runs simulations with it. & both; the agent gets licensed values only if the licence holder releases them & \S\ref{sec:analysis}, \S\ref{sec:sessa} \\\addlinespace
ISO records & Records what the ISO reporting standards ask for and lists the open items. Checks the energy scale after the published summary of ISO~15472. & both; energy-scale check: agent; confirming a statement: window & \S\ref{sec:analysis} \\\addlinespace
Joint fits and learned background & Fits several windows of one spectrum with one model and gives the joint covariance; names parameters that the data cannot separate. The learned background, bg-NN, is not yet peer reviewed. & both & \S\ref{sec:analysis} \\\addlinespace
Complete package and deposit & Writes reports, data, figures, checksums and a snapshot that opens again in the program. Prepares a dataset for deposit in a repository. & package: both; deposit: window & \S\ref{sec:packages}, \S\ref{sec:data} \\\addlinespace
MCP interface & Offers 36 tools, from loading a file to the finished package. Fits run through the same code as in the window. & agent & \S\ref{sec:mcp} \\\addlinespace
\bottomrule
\end{tabular}
\end{table}

The program is installed as a Docker version built from the source or as a Python package (\S\ref{sec:install}); in both forms its window is a page in the web browser, and an AI agent reaches it through MCP (\S\ref{sec:mcp}).

The window also holds a built-in assistant that answers questions about an analysis. It is instructed to use only the program's own numbers and reference data, but the program does not check every number in its reply. The user starts every fit. The assistant works with a local or a hosted model; for confidential work it must be fixed to a local one (Appendix~\ref{app:connections}).

\textbf{Classroom.} For teaching and self-study the program has a Classroom, which is switched on in the Setup. Eight exercises and three fit challenges use synthetic spectra whose true peaks and background are known, so students can compare the positions, widths and areas of their peaks with the true values. Teachers can edit the exercises and write their own. It is meant for practice, not for grading, because the answers come with the program.

\section{Data organisation}
\label{sec:data}
The program keeps the data, the analyses and what they rest on in one data folder. Raw files, analysis versions, fit models and packages are linked by checksum, so anyone who holds the files can check later that they are the ones a result came from. Papers are linked by their DOI.

\begin{itemize}
\item \textbf{A local data folder} holds the datasets, the Setup profile, the fit models, the literature, the logs, the reference spectra once loaded, and any stored access keys. It is the mounted volume \code{/data} in the Docker version and by default \texttt{\textasciitilde/Documents/XPS Analyst} in the Python package.
\item \textbf{Append-only.} Each raw file is stored once in a dataset, under its SHA-256 checksum. Analyses are saved as versions v1~\ldots~v$n$; earlier ones stay as saved, and only the latest can be continued. Saving writes a new version when the results, the report texts, the ISO statements or a named X-ray source have changed, for example after a new fit or with a new title; if none of them has changed, no new version is written.

\item \textbf{File formats.} The program reads PHI spectra and images, VAMAS files (ISO~14976~\cite{dench1988vamas}), SPECS Prodigy exports and plain-text spectra. Table~\ref{tab:formats} lists the files it was tested with, and Appendix~\ref{app:formats} gives the rules for each format. Files in the native formats of Thermo, SPECS and Scienta are refused, and the message names an export as VAMAS as the way. Acquisition values that a file does not state are listed as \code{absent}, so that a report says ``not recorded'' instead of a typical value. Two values can be filled in, and are then marked as such: the photon energy (Al~K$\alpha$) and, for one PHI geometry, the take-off angle.
\item \textbf{Images.} PHI SXI and photo images open in a viewer and can be placed in the report as figures.
\item \textbf{The Data vault} shows the datasets with their raw files and analysis versions. It exports a dataset as one HDF5 file and prepares a bundle for deposit, with the data, the ISO report, metadata, and notes on citation and licences; the licence of the data is CC BY 4.0 unless the user chooses another. The user uploads the bundle to a repository by hand or, after a preview, sends it to Zenodo as a draft, which the user checks and publishes there. An AI agent can search the stored datasets and load a stored raw file; it cannot send a bundle.
\item \textbf{A fit-model library.} A peak set (states, ties, window, background) can be saved as a named model, except a set that contains a multiplet. A saved model cannot be changed, so a fit always points to the model it was made with. Models can be applied to a new spectrum, exported, and imported by a colleague with their origin recorded; a model the user fitted can also be sent to Zenodo as a draft. Each model lists its uses: the first fit of each region, but not repeated fits and series fits.
\item \textbf{A literature library} lists 2673 entries: mostly papers cited by NIST's XPS database (SRD~20)~\cite{nist_srd20} or by SESSA, and the program's own sources. For 2375 it gives the citation, almost always from Crossref's public record; the other 298, from 1968 to 1998, could not be matched reliably to a publication, so the program shows only a short key, the year and the elements, and says so. The library is a bibliography; it holds no binding energies or other values from these databases. The user can add their own papers by DOI, by hand or from a BibTeX file, and a PDF to any entry. The PDFs stay in the data folder and are never part of a package or of a deposit bundle.

Of the user's own papers, the model behind the built-in assistant, which can be a hosted one, reads only the citations. Through MCP, an AI agent can search the library and cite from it. When the user asks for it, the agent also gets a stored abstract or a copy of a PDF. Before it gives a PDF, the program asks for the user's confirmation that an external AI may read it under the user's licences; it sees only what the agent passes on.

An agent can also import a folder of BibTeX files and PDFs. A preview shows what the program found and stores nothing; a second call copies the papers and leaves the folder as it is. PDFs that the program cannot match are listed, and the user can say which papers they are. The citations in the BibTeX files are not checked, and the agent sees the file names of the folder.

\textbf{Licences are the user's responsibility.} Papers and abstracts may be protected by copyright, and neither the program nor its author can check whether a use is covered by the user's licences. An agent that can open files on the user's computer can also read the PDFs without the program. \textbf{The program therefore asks the user to confirm that an external AI may read the PDFs under the user's licences: before it stores the PDFs of an imported folder, and again before it gives an agent any PDF.}
\item \textbf{Who and what.} Operator, experimentalist and instrument come from the Setup page and are marked \code{self-declared}; the program has no accounts and no identity service. An operator or instrument model read from the data file is recorded separately and marked as from the file.
\end{itemize}

\begin{table}[tb]
\small\raggedright
\caption{Measured files with which reading was tested. ``Equal'' means that the energy and intensity of every point agree with a separate reading of the file. The test was made with a test build of version 1.1.0 and holds for these files; files of other instruments may differ.}
\label{tab:formats}
\begin{tabular}{@{}>{\raggedright\arraybackslash}p{0.25\textwidth}>{\raggedright\arraybackslash}p{0.25\textwidth}>{\raggedright\arraybackslash}p{0.1\textwidth}>{\raggedright\arraybackslash}p{0.3\textwidth}@{}}
\toprule
\textbf{Maker} & \textbf{Format} & \textbf{Files} & \textbf{Result} \\
\midrule
PHI VersaProbe~III & \code{.spe} & 11 & equal; seven also equal to MultiPak's VAMAS exports of the same files \\\addlinespace
PHI VersaProbe~III & \code{.pro}, \code{.ang} & 2 and 2 & equal; for \code{.ang} the comparison used the program's own table of the blocks and is less independent \\\addlinespace
PHI & \code{.lin} & none & tested with synthetic files only \\\addlinespace
PHI VersaProbe~III & VAMAS, from MultiPak & 7 & equal \\\addlinespace
Kratos AXIS Ultra DLD~\cite{radnik_data} & VAMAS, from CasaXPS & 2 & equal; 26 spectra \\\addlinespace
Scienta Omicron ESCA+~\cite{pruessner_data} & VAMAS & 59 & equal \\\addlinespace
Scienta R3000~\cite{pynxtools_xps} & text export & 7 & equal; the header is not read: the program assumes Al~K$\alpha$ and says so, although these files state other photon energies \\\addlinespace
SPECS & Prodigy export, \code{.xy} & 1 & equal; 116 spectra \\\addlinespace
Thermo, SPECS, Scienta, NeXus & \code{.vgd}, \code{.vgx}, \code{.sle}, \code{.xml}, \code{.ibw}, \code{.nxs} & 51 & refused; the message names VAMAS as the way \\\addlinespace
\bottomrule
\end{tabular}
\end{table}

\emph{Where to check:} the README's section ``Supported files''.

\section{\texorpdfstring{Analysis methods}{Analysis methods}}
\label{sec:analysis}
The physics is a headless Python library, \code{xpsfit}, built on lmfit and lmfitxps~\cite{hochhaus_lmfitxps}. When the work requires it, the analysis \textbf{records} what the ISO standards ask for; it does not certify anything.

\textbf{Line shapes.} Peaks are Doniach--\v{S}unji\'{c} singlets and spin-orbit doublets convolved with a Gaussian, as in lmfitxps~\cite{hochhaus_lmfitxps}. The doublet partner sits at higher binding energy with the statistical branching ratio (p~2:1, d~3:2, f~4:3) and the recipe's spin-orbit split. A Coster--Kronig factor can broaden the partner's Lorentzian: it is 1 by default, held at a tabulated value in the Fe, Ni and Cu~2p recipes, and fitted in the chemical-state cards of Fe~2p and Ti~2p. Curated recipes exist for eight lines (Au~4f, C~1s, Cu~2p, Fe~2p, Ni~2p, O~1s, Si~2p, Ti~2p); any other line is fitted with a generic model, whose split is free unless a reference value fixes it. The peak positions in the recipes are transcribed from the literature: for metallic Ti and Fe and for TiO$_2$ from Biesinger et al.~\cite{biesinger2010,biesinger2011}, otherwise from the source given with the value or from handbook reference positions. Values that the published evidence does not settle, or that are known only from a secondary citation, are marked as provisional.

\textbf{Backgrounds}, each over an analyst-chosen window:

\begin{itemize}
\item \textbf{Shirley}: by default the iterative Shirley background, calculated before the fit and subtracted. Its level at each end of the window is the mean of several measured points, up to 1~eV, fewer when a line is near. Fitted with the peaks, it is the Shirley background of lmfitxps~\cite{hochhaus_lmfitxps}, which is calculated differently.
\item \textbf{Tougaard}: by default computed once and subtracted before the fit, with the universal two-parameter cross-section $K(T) = B\cdot T/(C + T^2)^2$ and $B = \SI{2866}{\electronvolt\squared}$, $C = \SI{1643}{\electronvolt\squared}$ unless the analyst sets them. Fitted with the peaks, it takes Hesse's four-parameter form $K(T) = B\cdot T / ((C + C_\mathrm{d}\cdot T^2)^2 + D\cdot T^2)$ with the loss integral of lmfitxps 4.2.0~\cite{hochhaus_lmfitxps}. In both cases the program by default adds a constant floor $c$ under the line: background $= c + \int K(T)\,(J - c)\,\mathrm{d}E'$. When subtracted, $c$ is the mean of the counts in the last 2~eV at the low-binding-energy end of the window. When fitted, $c$ and $B$ start from the values above, while $C$, $C_\mathrm{d} = 1$ and $D = 0$ are held; the analyst can free them, but they are often not identifiable together.
\item \textbf{Linear}; \textbf{constant}, a flat floor at the lower of the two window ends, for band and Fermi edges; and \textbf{slope}, the slope background of Herrera-Gomez as implemented in lmfitxps~\cite{hochhaus_lmfitxps}.
\item \textbf{bg-NN} (the default): a compact 1D U-Net trained on SESSA-simulated spectra that predicts the inelastic background over the window, with the peak regions blanked and in-painted. Two five-seed ensembles ship: a ``Voigt'' variant (the default), trained with lifetime wings, and a ``Gaussian'' variant, which reads Lorentzian wings as background. In a single-region fit the background is by default predicted twice: after the first fit the fitted wings outside the blanked peak regions are removed, the Gaussian ensemble predicts the background again, and the peaks are refitted. This step can be switched off. The band shown in the window belongs to the first prediction: it is a \SI{95}{\percent} band calibrated on simulated spectra of materials not used to train the network, and it is not part of the $\pm$ of the areas. For a window narrower than about 7~eV the program warns that the background is poorly constrained. The bg-NN is \emph{not yet peer reviewed (use with caution)}~\cite{bgnn_weights}.

\item Shirley, Tougaard and slope can also be \textbf{active}, i.e.\ fitted together with the peaks on the raw counts; the bg-NN and the linear and constant backgrounds are always subtracted first.
\end{itemize}

\textbf{Joint fits.} One model can cover several windows of one spectrum. A doublet whose partner lies in another window stays one state; centres, widths, branching or areas can be tied across regions; and the areas come with their joint covariance, so at.\% and element ratios carry a~$\pm$. The windows must belong to one measured energy scan; regions acquired as separate scans are fitted one by one.

\textbf{Identifiability.} When the data cannot separate two parameters, the fit names them (``s0\_center and s1\_center are degenerate: the data cannot separate them. Fix one, tie them together, or merge the components.''), in addition to the empty standard error.

\textbf{Energy scale.}
\begin{itemize}
\item \emph{Calibration:} the reference position is \textbf{fitted} (Voigt on a linear background for a core line; an erf step for the Fermi edge), with its standard error, or typed by the analyst and recorded as typed; the same shift is then added to all energies.
\item \emph{ISO~15472 scale check:} offsets of Au~4f$_{7/2}$, Cu~2p$_{3/2}$ and Ag~3d$_{5/2}$ or Cu~L$_3$VV against the reference energies of Seah's published summary of the standard~\cite{seah2001iso15472}, for unmonochromated Al~K$\alpha$ and Mg~K$\alpha$ and monochromated Al~K$\alpha$, with the scale error, the linearity residual and $\sigma_\mathrm{R}$ from repeats. The check is implemented \textbf{from the summary, not the full standard}: the standard's peak-location rule, $U_{95}$, control-chart limits, the re-calibration interval and the monochromator annex are not implemented, and the record therefore never says ``in calibration''. Appendix~\ref{app:iso15472} compares the check with a full implementation of the standard, on made-up spectra.
\end{itemize}

\textbf{Quantification.} $\text{at.\%}(i) = (A_i/\mathrm{RSF}_i)\,/\,\sum_j (A_j/\mathrm{RSF}_j)$, with the area and the relative sensitivity factor (RSF) on the \textbf{same spin-orbit basis} (whole doublet or one $j$-term). The program checks whether an area holds one line of a doublet or both, and chooses the factor for it. If the two lines come from separate fits, each peak must carry the name of its own line; with the same name for both, the at.\% of the element is too high, without a warning. If one composition holds peaks with one line of a shell and peaks with both, the program warns that the at.\% can be too low. For a factor typed by hand it gives no warnings about the lines of a doublet. A tie between regions by atoms always counts both lines; it must not be used for a line whose partner lies in no window.

\textbf{Fit window.} If the fit window ends close to a line, the at.\% of the element can be much too low: a part of the line is cut off, and the background takes some of its area too. In two calculated Ti~2p examples with a Shirley background, the at.\% was 9 to \SI{36}{\percent} too low, without a warning, when the window ended 1.5 to \SI{0.7}{\electronvolt} beyond the centre of the weaker line; the error can be larger. The program warns only if more than about a fifth of one line of a fitted doublet lies outside the window and the other line is at least partly inside, and even then not always. It does not notice a cut through a single peak, or through a line whose partner lies outside the window. No warning therefore does not mean that the window is right. The window should reach well beyond every fitted line, and end well before a line that is left out.

\textbf{What is counted.} Satellites are counted in their element's area by default, since the tabulated cross-sections are totals; the analyst can exclude them. The sum runs over the fitted peaks of one file, of one tab or of the whole session, as the analyst chooses.

\textbf{X-ray source.} Quantification covers only Al~K$\alpha$ and Mg~K$\alpha$ (Wagner's factors Al~K$\alpha$ only). When the file names no X-ray source, it must be named first, and a source named by an AI agent is marked as such (\S\ref{sec:mcp}). There are two exceptions. The composition stored with a joint fit is then calculated for Al~K$\alpha$ (\S\ref{sec:limits}). If the whole session is quantified as one sample, only the first file is checked: when it was measured with Al~K$\alpha$, a later file without a source is also calculated for Al~K$\alpha$, without a message.

\textbf{Transmission.} For a PHI file whose header carries the analyser's calibration pair $a$, $b$, and for a VAMAS file exported by PHI, whose comment carries that header, the areas are corrected by default for the analyser transmission: $T = E_\mathrm{p}\,\bigl(a^2/(a^2+\rho^2)\bigr)^{b}$ with $\rho = E_\mathrm{k}/E_\mathrm{p}$, each region at its own pass energy $E_\mathrm{p}$ and relative to C~1s, so that $\mathrm{RSF}_i$ in the formula above becomes $\mathrm{RSF}_i\,T_i/T_\mathrm{C\,1s}$.

A VAMAS file from any instrument may instead give the transmission itself, as a column beside the counts. Each line then takes the value of its own block, relative to a reference line of the composition, so the column's scale does not matter. By default the column is used only when a PHI header in the file states that its intensities are not yet corrected. For other makers it is used only when the analyst chooses it; the analyst must know that the intensities are uncorrected. The program refuses blocks whose scales contradict each other, blocks that cannot be compared with each other and look individually normalised, and zero, negative or unknown values. Any other scale that it cannot check is used only by the analyst's choice, with a warning.

One composition takes its transmission from one kind of source: PHI pairs, from one file or several, or the column of a single file. When any of its regions lacks a usable pair or a pass energy, no row is corrected, and each row says why.

Not corrected are the areas of files that a PHI header marks as already corrected, of files that give no transmission, of SPECS Prodigy exports and of text files. If a file with a PHI pair names an analyser mode other than constant pass energy, it is corrected only by the analyst's choice. Wagner's factors already contain a spectrometer's transmission, and the analyst's own factors are used as given. A composition that mixes typed factors with factors from a table is refused.

The correction has been checked on PHI exports; for other instruments it has been tested only with synthetic files (\S\ref{sec:limits}). With a PHI pair, the program warns when a composition mixes pass energies and when the kinetic energy of a line exceeds 26 times the pass energy; with SPECS exports, it warns when the regions differ in pass energy or lens mode, or when these are not known. The analyst chooses automatic, header, column or no correction, and the record states what was applied.

\textbf{Caveat.} In the Quantify window, the composition preview and the session summary, the at.\% stand with a caveat that says what entered them: which transmission correction was applied, or that \textbf{no transmission correction} was applied and that lines should be compared at equal pass energy and similar kinetic energy. For Scofield RSFs it adds that \textbf{no inelastic mean free path and no angular term} enter; for the analyst's own factors it says that they are used as given. In the reports the caveat stands under the composition table.

\textbf{Uncertainty and sensitivity factors.} The $\pm$ on an at.\% is the statistical error (1$\sigma$) of the fit, as if the model were right, with the RSF held fixed. The default RSFs are Scofield cross-section ratios for the main lines of 34 elements, from the 1973 report~\cite{scofield1973}, read from its 2020 digitisation~\cite{kalha2020scofield}; for Mg~K$\alpha$ they are interpolated to the line's energy. Wagner's empirical factors~\cite{wagner1981}, for 27 of these elements, are there for comparison only. The two tables are a starting set: users can build a table for their own instrument and upload it on the References page. The table is kept in the browser, not in the data folder, so the file should be kept as well. Good places to start are the digitised photoionisation cross sections of Scofield~\cite{kalha2020scofield} and of Yeh and Lindau~\cite{kalha2020yeh}; they still have to be turned into sensitivity factors for the instrument. A line without a factor in the Scofield or Wagner table, for example of Cl, K, Ca, Zr, Ba or Pb, is named and left out of the 100~at.\%, so the values of the other elements are then too high. The user's own table needs a factor for every line of the composition; if one is missing, the composition is refused and the line is named. The program contains no RSF table computed with SESSA (\S\ref{sec:outlook}). Each record states the basis and geometry of the published RSF tables, as ISO~18118 asks.

\textbf{Oxide thickness.} The program calculates the thickness of SiO$_2$ on silicon from the Si~2p oxide/substrate intensity ratio (Seah and Spencer~\cite{seah_spencer_sio2}, the method that ISO~14701 standardises), at one angle or several. The analyst gives $R_0$ with its source and the orientation of the substrate.

\textbf{Reporting.}
\begin{itemize}
\item \emph{ISO~19830:} every constraint is written from the parameter set the solver \textbf{finished with}, not from what was typed in, and on the binding-energy axis. Gaussian widths are reported as FWHM, Lorentzian widths as $\sigma$, with the FWHM beside it in the results file.
\item \emph{The ISO surface checklist:} items from ISO~20579-1:2024, ISO~20579-2:2025, ISO~16243:2011 and ISO~19830:2015, each with its clause and its level (shall / should) and the status \emph{recorded}, \emph{default}, \emph{not recorded} or \emph{not applicable}. It is a list, not a verdict: there is no score, and it never blocks a save.
\end{itemize}

\emph{Where to check:} the test suites of the library and of the backend, which \code{make test} runs (README, section ``Develop and test'').

\section{\texorpdfstring{Output: complete packages}{Output: complete packages}}
\label{sec:packages}
An analysis is handed on as a \textbf{package}, in a form that someone else can open, check and continue (\S\ref{sec:problem}). As a download it is a \code{.zip} with:

\begin{itemize}
\item \code{append_manifest.json}: what is inside, with the SHA-256 of the raw inputs and of the ISO surface report;
\item the reports: an HTML report and its LaTeX source with the figures as files, which compiles in Overleaf or with any TeX installation. The program ships no TeX; a PDF can be made in any form of the program by printing the HTML report from the browser. Images placed as figures (\S\ref{sec:data}) are in both reports; they add no number to the results;
\item the fit-window data and the composition as CSV files, the results as JSON, publication-draft figures, and for a series every fitted frame;
\item the \textbf{raw files} that were loaded from the computer; a raw file opened from the data folder is named by its SHA-256 and is not copied into the \code{.zip};
\item the \textbf{session snapshot}: opening the package in the Analyst restores every spectrum, region, window, background, card, tie and fitted curve, so the analysis can be checked or continued; for a series the trend comes back, and the curves of the single frames are fitted again on demand; by default, a \code{.zip} is refused when its snapshot and raw files unpack to more than 128~MB together, or one of them to more than 64~MB;
\item the ISO surface report, with the checklist in it.
\end{itemize}

\section{The MCP binding: AI within a framework of scientists}
\label{sec:mcp}
The program is a worked example of how AI can be used in scientific work inside a framework made from, by and for scientists.

\begin{figure}[tb]
\centering
\includegraphics[width=0.92\textwidth]{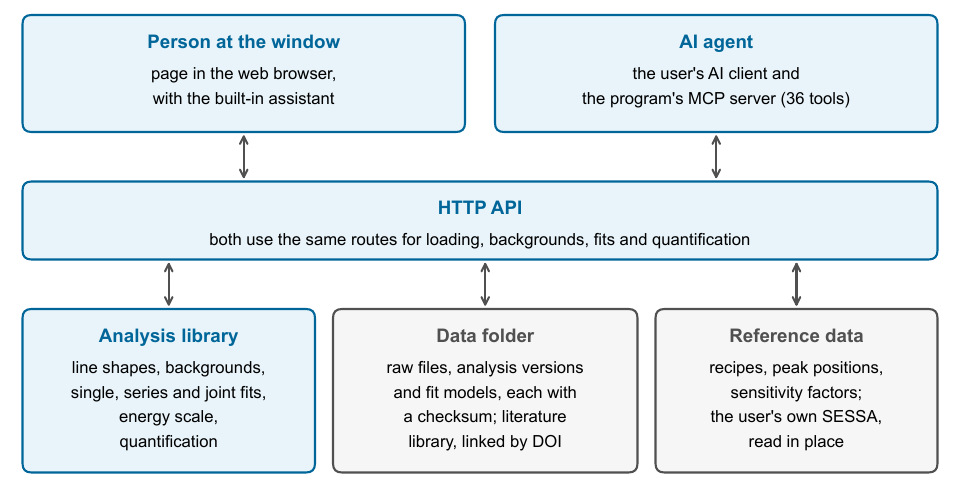}
\caption{Architecture of the program. The person at the window and the AI agent use the same HTTP API, which runs on the user's own computer. An agent can search the literature library and import a folder of papers; when the user asks, it also gets a copy of a paper's PDF.}
\label{fig:architecture}
\end{figure}

\textbf{What the agent reaches.} Through MCP, an AI agent can search the stored datasets and load a raw file. It can calibrate, subtract backgrounds, fit one spectrum, a series or several windows together, and quantify. It can use and save fit models, look up reference data and the user's own SESSA, search the literature library, propose simulations, list the open items of the ISO checklist, and write a package. It does this on the same data folder and through the same HTTP API as the person at the window (Figure~\ref{fig:architecture}).

\textbf{What stays in the window.} Adding raw files to the data folder, exporting a dataset, sending anything to Zenodo, editing and removing papers, placing images, the settings, and confirming a statement in the ISO checklist. An analysis saved by an agent names its raw file by checksum but does not store the file; the user adds it in the window.

The program is built agent-first: loading, backgrounds, fits and quantification in the window go through the program's own HTTP API, and the MCP server turns that API into 36 task-sized tools, which \code{AGENT.md} lists. A user's own AI client (the Claude desktop app, Claude Code, Codex or any MCP client) then becomes the model, and the Analyst is the instrument. The client starts the server itself; \code{AGENT.md} gives the entry for each client. The tools of the MCP server for loading, calibrating, fitting, plotting, quantifying and writing a package were tested with twelve AI models from four providers, in one run each on one synthetic spectrum, with a test build of version 1.1.0 (end of this section and Appendix~\ref{app:agents}). The tools for SESSA simulations were tested with the same twelve models, in one run each.

\textbf{The rules that make it scientific rather than conversational:}

\begin{enumerate}
\item \textbf{Handles and numbers, not arrays.} Spectra, backgrounds and fits come back as handles with a compact summary; arrays leave only as files. No tool changes a loaded spectrum: calibration gives a new handle and leaves the old one as it was.
\item \textbf{The program's numbers only.} Peak positions and areas come from the fitter, starting values from the recipe library unless the call sends its own or uses a saved model, and sensitivity factors from the RSF table, which is named in every row. Acquisition values the file does not hold come back as \code{absent}, to be reported as absent.
\item \textbf{A refusal is a result.} The agent gets the reason, reads it and does not retry blindly.
\item \textbf{Writes are few and named.} Four tools change the analyst's libraries or datasets: \code{xps_package_write}, \code{xps_fitmodel_save}, \code{xps_fitmodel_import} and \code{xps_library_import}. The documentation tells users to leave them on \emph{ask} in the client's permissions; the program cannot see what the user agreed to in the chat. A simulation is queued only when the agent calls \code{xps_simulate} with \texttt{run: true}. Every fit is also logged in the data folder; where the program fits a layer of a series from two starts, only the kept fit is logged.
\item \textbf{What an agent passes on is not yet the analyst's statement.} An agent can pass on the analyst's words for some items of the ISO checklist. Such an item stays open and carries the words ``passed on by an AI agent, not confirmed by the analyst'' until the analyst confirms it in the program; an agent cannot confirm it. An X-ray source named by an agent is marked in the same way beside the at.\%.
\item \textbf{The door.} The program has no login. The Docker version is published on 127.0.0.1 only, by the port line in \code{docker-compose.yml}, and this line is its access control. Whoever opens the port to other computers must also set a token (\code{XPS_MCP_TOKEN}) and name the host (\code{XPS_ALLOWED_HOSTS}); the Python package refuses to serve on all interfaces without a token. The token guards writes and stored data; loading and fitting stay open. The port itself is free to choose, for example when 8080 is already in use: with \code{XPS_PORT} in the settings file \code{.env}, or with \texttt{-{}-port} in the Python package. In the Python package, the entry of the AI client must then name the new address (\texttt{-{}-url}). The MCP server sends its requests only to the Analyst. Its answers, with results, plots and any abstract or PDF the user asked for, go to the user's AI client; with a hosted model they reach that model's provider.
\item \textbf{Licensed reference values stay home.} Over MCP, records from the user's NIST SESSA come back with names and citations but without values, unless the licence holder releases them (\S\ref{sec:sessa}).
\item \textbf{Look before reporting.} The server's instructions tell the agent to plot every fit and look at it, and to quote with every at.\% which transmission correction was applied and, for Scofield RSFs, that they contain no inelastic mean free path.
\end{enumerate}

\subsection*{A worked example}
\label{sec:example}
\begin{sloppypar}
An analyst connects Claude to the Analyst and types: \emph{``Load \code{/data/cu_foil_survey_and_hr.spe}. Calibrate on C~1s at \SI{284.8}{\electronvolt}, fit Cu~2p and O~1s, quantify with Scofield, show me the fits and prepare a package but don't write it.''} In the Docker version the agent reads files from the mounted data folder: the file is put there and named as \code{/data/...}. The session runs as follows (abridged; numbers shown as $\langle\ldots\rangle$: an illustration of the call sequence, not a recorded run).
\end{sloppypar}

\begin{longtable}{>{\raggedright\arraybackslash}p{0.035\textwidth}>{\raggedright\arraybackslash}p{0.345\textwidth}>{\raggedright\arraybackslash}p{0.52\textwidth}}
\toprule
\textbf{\#} & \textbf{agent calls} & \textbf{the Analyst answers} \\
\midrule
\endhead
1 & \texttt{xps\_load \{path\}} & \texttt{sp\_\ldots} handles for the survey and each high-resolution region; hv, BE range, pass energy, step; \texttt{absent: ["charge compensation", \ldots]} \\
2 & \texttt{xps\_survey \{handle: survey\}} & detected peaks with suggested lines (Cu~2p, O~1s, C~1s); the Cu~LMM peaks are not named as such unless the user's SESSA is bound \\
3 & \texttt{xps\_calibrate \{handle: C 1s, range, reference: 284.8, apply\_to: [Cu 2p, O 1s]\}} & fitted position $\langle\ldots\rangle \pm \langle\ldots\rangle$~eV (its standard error), and new handles for the shifted regions, which the next steps use \\
4 & \texttt{xps\_recipe \{element: Cu, transition: 2p\}} & split, branching 2:1, FWHM range, a note on the chemical states, and the caveat that a recipe is only a starting point \\
5 & \texttt{xps\_background \{handle: Cu 2p, method: shirley, region\}} & \texttt{bg\_\ldots} \\
6 & \texttt{xps\_fit \{handle, element: Cu, transition: 2p, region, background, states\}} & \texttt{fit\_\ldots}: centres, FWHM, areas $\pm$ $\sigma$; identifiability: e.g.\ \emph{two satellite components degenerate: tie or merge} \\
7 & the agent ties the satellite widths and refits & identifiability clean \\
8 & \texttt{xps\_plot \{handle: fit\_\ldots\}} & PNG of data, background, components, residual; the agent looks before reporting \\
9 & same for O~1s & \texttt{fit\_\ldots} \\
10 & \texttt{xps\_quantify \{fits, source: scofield\}} & at.\% per element $\pm$ (statistical error of the fit, RSF fixed) and a line that says which transmission correction was applied \\
11 & \texttt{xps\_package\_preview \{\ldots\}} & completeness check, list of files, ISO checklist: \emph{charge correction: recorded; specimen handling: not recorded} \\
\bottomrule
\end{longtable}

The agent's reply contains the composition with the line on the transmission correction, the figures, and the checklist's open items as questions (``How was the specimen handled before analysis?''). Writing the package waits for the analyst's click when the tool is left on \emph{ask} in the client. Every number in the reply comes from a stored result of the program. The agent can also write the analysis as a session file, which the analyst opens in the window to check, change and accept it.

\begin{figure}[!t]
\centering
\includegraphics[width=\textwidth]{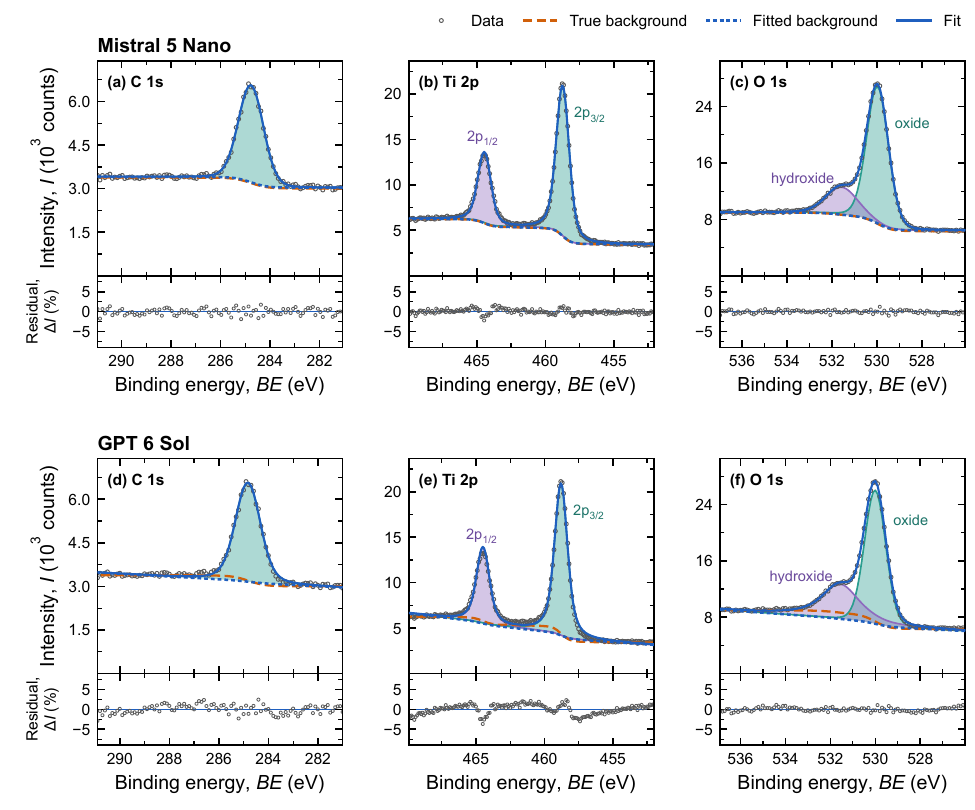}
\caption{Two of the twelve runs on the synthetic TiO$_2$ example (Table~\ref{tab:agentruns}), with the true background, the one the example was made with. It is a Shirley background calculated from the known peaks, so a Shirley fit can match it; measured spectra can behave differently. (a--c)~The run closest to the known values; its largest difference is 0.44~at.\%. (d--f)~The run furthest from them, with 1.56~at.\%; here the background was fitted together with the peaks and deviates from the true one. The filled areas are the fitted peaks on the fitted background, named as in the example. The residual $\Delta I$ is the data minus the fit, in per cent of the highest point in the window, on the same scale in all panels. The binding energies are those after each model's own calibration. With one run per model, this is not a ranking.}
\label{fig:agentfits}
\end{figure}

\textbf{One task given to several AI models.} Twelve models from four providers were given the same file and the same prompt, with a test build of version 1.1.0 (Table~\ref{tab:agents}; every run is listed in Appendix~\ref{app:agents}). The file is the program's synthetic TiO$_2$ example with carbon, whose true areas are known. The prompt asked for a Shirley background and for the fit windows named in the file. The file also names the sample and suggests a recipe and the Ti(IV) state for Ti~2p; the model chose the peaks and their limits. The prompt told the models not to look for the true values. All twelve runs ended with a stored composition. Ten of them lie within about 0.5~at.\% of the known values and within 0.13~at.\% of each other. The other two are off by up to 0.8 and 1.6~at.\%: one used other fit windows than the file names, the other fitted the background together with the peaks. The program does the calculation, so models that make the same choices get the same numbers, and another choice can change them. Figure~\ref{fig:agentfits} shows the run closest to the known values and the one furthest from them. The ten share a small offset (C about 0.5~at.\% too low); it is larger than the stated $\pm$, which holds only the counting statistics. The main cause of this offset is the background: a fitted Shirley background is tied to the counts at the edges of the window, where noise and the tails of the peaks shift it. In these ten runs it lies slightly above the true one. The area between the two is about 6\,\% of the C~1s area, but only 1 to 2\,\% of the Ti~2p and O~1s areas. This is agreement in one run per model on one synthetic spectrum. It is not an independent confirmation, not a ranking and not a test of repeatability. A follow-up study is in preparation.

A second task tested the SESSA tools, with the program built from the source archive of version 1.1.0 and the author's own SESSA licence. These twelve models were each given the sample data and asked to simulate two SiO$_2$ films on silicon; the 24 films were between 0.25 and 6~nm thick. All 24 simulations finished with the requested thickness. The ratio of the O~1s to the Si~2p area, evaluated afterwards from the simulated spectra, rises with the film thickness, as expected; for the thickest films it scatters by about \SI{10}{\percent}. This shows that the models can operate the tools; it does not test the simulations against measurements. What the models report must still be checked: eleven read the position of the O~1s peak from the simulated spectra, but one reported the usual value for SiO$_2$, which these spectra do not show.

\addtocounter{table}{-1}\begin{table}[!ht]
\small\raggedright
\caption{One synthetic spectrum analysed by twelve AI models through the program: lowest and highest value of the runs of each provider. O/Ti is above 2 because the hydroxide in the example is counted.}
\label{tab:agents}
\vspace{4pt}

\begin{tabular}{@{}>{\raggedright\arraybackslash}p{0.25\textwidth}>{\raggedright\arraybackslash}p{0.07\textwidth}>{\raggedright\arraybackslash}p{0.13\textwidth}>{\raggedright\arraybackslash}p{0.13\textwidth}>{\raggedright\arraybackslash}p{0.13\textwidth}>{\raggedright\arraybackslash}p{0.13\textwidth}@{}}
\toprule
\textbf{Provider (client)} & \textbf{Runs} & \textbf{C (at.\%)} & \textbf{Ti (at.\%)} & \textbf{O (at.\%)} & \textbf{O/Ti} \\
\midrule
Known values &  & 22.89 & 21.83 & 55.28 & 2.532 \\\addlinespace
Anthropic (Claude app) & 4 & 22.37--22.42 & 22.04--22.06 & 55.53--55.60 & 2.517--2.522 \\\addlinespace
OpenAI (Codex) & 6 & 21.82--23.19 & 21.03--22.07 & 55.51--56.84 & 2.515--2.664 \\\addlinespace
Google (Antigravity) & 1 & 22.42 & 22.06 & 55.53 & 2.517 \\\addlinespace
Mistral (Vibe) & 1 & 22.45 & 21.94 & 55.60 & 2.534 \\\addlinespace
\bottomrule
\end{tabular}
\end{table}

The AI does the bookkeeping and the repetition, the physics stays in code that people can read and check, and the human signs the result.

\section{\texorpdfstring{Reference data and simulations with SESSA}{Reference data and simulations with SESSA}}
\label{sec:sessa}
The program does not ship NIST's reference database SESSA (Standard Reference Database 100)~\cite{nist_srd100,smekal2005sessa}, which users can get \href{https://www.nist.gov/srd/nist-standard-reference-database-100}{from NIST} and hold under their own licence (\S\ref{sec:licence}). A user who holds SESSA names its folder in the settings. The Analyst then reads SESSA's database in place and answers queries on element lines and chemical states from it. The release itself carries no NIST line table: NIST databases reach the program only as copies that the user holds and adds (their own SESSA, or a licensed copy of NIST SRD~20). A copy of SRD~20 is kept in the data folder; it and any stored access keys should be removed before the folder is handed on. The release holds, among others, fit recipes and multiplet templates transcribed from the literature (\S\ref{sec:analysis}), peak positions read from spectra simulated with SESSA (CC BY 4.0), cross-section tables adapted from CC BY 4.0 digitisations of published tabulations (Scofield's~\cite{scofield1973,kalha2020scofield} among them), and a literature pack of citations and DOIs. The file \code{DATA_LICENCES.md} lists the reference data with their sources and licences.

The assistant and the MCP server do not send licensed values to a hosted model. This does not cover simulated spectra: an AI agent gets the results of a simulation, with the peak positions in them, also when it runs on a hosted model. The withholding has limits, among them: a peak energy that the user holds fixed is sent as it is, also when it came from SESSA; repeated line queries can narrow a value down; and a program that passes requests on to a remote model can count as a local model, and the assistant then sends it the values. The licence holder can release the values with a setting, and must use it only for a client whose model runs on their own machine; the program does not check this. It is not a lock: a program on the same computer can read the values from the Analyst's address or from the files on disk.

With SESSA bound, the Analyst can also \textbf{propose and run SESSA simulations}~\cite{smekal2005sessa} of layered or rough specimens; the density is required and never guessed. The proposal is checked before anything is queued. In the window it is shown with its inputs and waits for the user's click on Run; an agent queues it only by calling the tool with \texttt{run: true}. Simulations need the Docker version, where they run in a companion container with the user's own Linux SESSA (\S\ref{sec:limits}); no SESSA program or data is in the image. Look-ups from a bound SESSA work in every form of the program.

\emph{Where to check:} the README's section ``The SESSA option''.

\needspace{9\baselineskip}\section{\texorpdfstring{Availability}{Availability}}
\label{sec:availability}
\subsection{Installation}
\label{sec:install}
Version 1.1.0 is published as one record on Zenodo, with one DOI. The record holds the source code, this white paper and an example table for loading the analyst's own sensitivity factors, as well as a Python package (wheel, with the command \code{xps-analyst}) for installation in a virtual environment; it needs Python 3.11 or later, is installed with the record's file \code{constraints.txt} and is not on PyPI. The user builds the Docker version from the source with a few lines given in the README; this needs Docker with Compose~v2 and an internet connection. An earlier test build was installed and started with Docker Desktop on one computer with Windows 10. The README's lines for Windows follow Docker's documentation; it is not recorded whether they were used there exactly as written. The program was installed and started with Docker as the README describes, with a test build of this version: on macOS, on one Mac with Apple silicon, and on Linux, on one server with Ubuntu 26.04 and an x86-64 processor. No ready-made image is published. At the first start the user is asked whether to load computed reference spectra (XPS spectra computed with SESSA) from their own record~\doi{10.48436/snvsh-ank49}; nothing is loaded without a yes. The first choice loads about 163~MB; everything is about 5.3~GB. As long as the repository has not published the record, its DOI does not open, and the program says so instead of loading. The release contains no ready-made desktop application; signed desktop apps are planned (\S\ref{sec:outlook}).

The program does not check for updates. It is written so that, until the user agrees, it contacts no outside server on its own, except one that is named in its environment. When access to a hosted model is given there, the assistant can use that model without a further question. It can also take a cloud model that Ollama lists; for confidential work it must be fixed to a local model. Appendix~\ref{app:connections} describes the connections one by one. This was checked in the source code; the connections of the running program were not recorded.

\emph{Where to check:} the file \code{SHA256SUMS} of the record and the README's section ``Install''.

\subsection{Licence}
\label{sec:licence}
\begin{itemize}
\item \textbf{Code:} GNU Affero General Public License, version 3 or (at your option) any later version (AGPL-3.0-or-later). Anyone may use, study, modify and share it; a modified version offered to others over a network must make its source available to them.
\item \textbf{bg-NN weights:} Creative Commons Attribution-NonCommercial 4.0 (CC BY-NC 4.0).
\item \textbf{This paper:} the text is licensed under Creative Commons Attribution 4.0 International (CC BY 4.0).
\item \textbf{Example table of sensitivity factors:} Creative Commons Attribution 4.0 International (CC BY 4.0); its sources are named in the text file beside it.
\item \textbf{Commercial licence:} a commercial licence for TU Wien's own code and the bg-NN weights (not the third-party libraries below) is available on request for uses that cannot meet the AGPL's terms or the weights' CC BY-NC 4.0, from TU Wien, through the Institute of Applied Physics. 
\item \textbf{Third-party parts:} lmfit (BSD-3-Clause) and lmfitxps~\cite{hochhaus_lmfitxps} (MIT; parts adapted, its notice kept; its licence file also carries a GPL-3 notice for one routine and a note on the origin of a second; the program calls neither), NumPy, SciPy, Django and the other libraries under their own licences; the licence texts of lmfit and lmfitxps are reproduced in the release's NOTICE.
\item \textbf{NIST databases} are not part of the program; SESSA is used under the user's own licence.
\end{itemize}

\emph{Where to check:} the files \code{LICENSE} and \code{NOTICE} in the source archive.

\subsection{How to cite}
\label{sec:cite}
\begin{quote}
M.~Valtiner, \emph{The Analyst \textbar{} XPS}, version 1.1.0, Zenodo, 2026. \doi{10.5281/zenodo.25711936}
\end{quote}

Each version has its own record and DOI. If you use the bg-NN background (the default), cite its record as well~\cite{bgnn_weights} and its paper, available as a preprint~\cite{valtiner_bgnn}.

\emph{Where to check:} the file \code{CITATION.cff} in the source archive, for the program; the bg-NN record has its own DOI~\cite{bgnn_weights}.

\section{\texorpdfstring{Limitations}{Limitations}}
\label{sec:limits}
\noindent\textbf{Results}
\begin{itemize}
\item \emph{Background and window.} As in any XPS fit, the area depends on the background and the fit window. The stated $\pm$ does not include this, so for important results compare two backgrounds and two windows.
\item \emph{bg-NN.} The default background is not yet peer reviewed. On measured spectra the true background is not known, so it is judged here by the ratios of line areas. By this measure the bg-NN is sometimes better and sometimes worse than Shirley's and Tougaard's backgrounds: on element standards, the ratios deviate from SESSA by typically \SI{15}{\percent} with the bg-NN and with Shirley's background, and by \SI{21}{\percent} with Tougaard's and with the bg-NN tied to the integration window~\cite{valtiner_bgnn}. The windows of that test end close behind the line, so it does not show what Tougaard's method can do. Among the known weak points of the bg-NN are an early rise in front of several metal lines, the region between strong lines that lie close together, as seen for Pt~4d, and broad, weak s lines; there the areas can come out too small. The bg-NN does not resolve sharp plasmon losses either. A study of sensitivity factors, in preparation, will test it further.
\item \emph{Fits.} If a parameter sits on its limit, for example the Lorentzian width, a weighted fit (the default) can stop where it began and return the areas, positions and widths of the fit without weights. The program says so; hold a width or an asymmetry at its limit and fit again. As in any peak fit, other start values can give other areas. Components ``not detected'' still count in the at.\% of a single or a joint fit; only series leave them out. If the fit is otherwise good, remove such a component and fit again.

In a joint fit with the default weights, the reduced $\chi^2$ is close to 1 by construction, even for a poor fit, so look at the curves and residuals. The $\pm$ of its at.\% and element ratios is too small, because it leaves out the counting error of a background that is subtracted before the fit. If the file names no X-ray source, the composition stored with a joint fit assumes Al~K$\alpha$ without saying so beside the at.\%; for another source, use the Quantify step.
\item \emph{Series.} The check for doubtful layers compares the layers with each other, so a model that is wrong in the same way in every layer can pass; look at the fits before using the numbers.
\end{itemize}

\needspace{5\baselineskip}\medskip\noindent\textbf{Files}
\begin{itemize}
\item \emph{Transmission.} The correction uses only values in the data file; without them, areas stay uncorrected. A separately measured curve cannot be loaded, but it can be included in the user's own sensitivity factors; they then hold only for that pass energy and lens mode. For VAMAS files from instruments other than PHI, the correction has been tested only with synthetic files.
\item \emph{Formats.} Native SPECS (\code{.sle}, \code{.xml}), Scienta and Thermo files are not read; export them as VAMAS or text. VAMAS has been checked on files from PHI, Scienta Omicron and Kratos, SPECS exports (\code{.xy}) on files from one instrument, and PHI line profiles (\code{.lin}) only on synthetic files. For these SPECS exports, the fit errors come out about a fifth too small. Power, spot size and take-off angle are not taken over from VAMAS files; they are then missing from the report unless the user enters them in the ISO checklist. This does not affect the fits, and nothing is lost: the original file is kept with the dataset, also in its HDF5 export. If an AI agent saved the analysis, the user must add the file in the window (\S\ref{sec:mcp}).
\item \emph{Plain-text files.} They must have binding energies: kinetic energies are usually read as binding energies, without a message. The photon energy is not read from the file, so choose the X-ray source yourself.
\end{itemize}

\noindent{}If you have problems with a file, please send us its header through ``Let us know'' (\S\ref{sec:outlook}): without the data, and without anything confidential, such as names of people and samples, comments or file paths.

\needspace{5\baselineskip}\medskip\noindent\textbf{ISO records}
\begin{itemize}
\item \emph{Energy scale.} The ISO~15472 check follows the published summary, not the full standard, and is less strict (Appendix~\ref{app:iso15472}). It is a quick check and does not replace a calibration to the standard.
\item \emph{Checklist.} It shows what is recorded, not whether the analysis is good. In version 1.1.0 its note on the goodness of fit calls every fit unweighted, which is wrong for the default, weighted fits; use the wording of the draft experimental section instead.
\item \emph{No button yet.} The ISO~15472 check and the oxide thickness run through a connected AI agent (MCP) or the HTTP API, not yet from the window.
\end{itemize}

\needspace{5\baselineskip}\medskip\noindent\textbf{Use and setup}
\begin{itemize}
\item \emph{One user, no login.} The program is meant for one person on their own computer and, as installed, can only be reached from there. Anyone who opens it to a network must first set an access token and name the host (\S\ref{sec:mcp}). The token protects stored data, not loading and fitting.
\item \emph{SESSA.} Simulations need Docker and the user's own copy of SESSA, under the user's own licence: the Linux version, free from NIST, on every operating system. On Apple silicon it runs under emulation.
\item \emph{Reference spectra.} The computed reference spectra can be downloaded only once their record at TU Wien Research Data is public; that download has not been tested yet. The rest of the program works without them.
\item \emph{Local AI models.} The program can also use a model on the user's own computer, but the tests in this paper used only hosted models, through MCP (\S\ref{sec:mcp}). Check a local model's answers with special care.
\item \emph{Papers.} When importing a folder of papers, check the preview: a wrong file name or link can attach a PDF to the wrong entry. Compare citations supplied by an AI agent with the paper; the Literature page does not mark them. Users are responsible for having the right to use and share their papers; the program cannot check this.
\end{itemize}

\section{\texorpdfstring{Conclusion and outlook}{Conclusion and outlook}}
\label{sec:outlook}
The main steps of an XPS analysis can be shared between a scientist and an AI agent without giving up traceability: the report states where its values come from, and both work through the same code; the scientist decides what is reported. Programs for science can be built this way; this one is offered as a worked example.

The following is planned; none of it is part of the version described here.

\begin{itemize}
\item \textbf{VAMAS.} The transmission correction checked on real exports from makers other than PHI, and the reading on files of further makers.
\item \textbf{Further native formats} (SPECS, Scienta, Thermo, and a converter for the files of other XPS software), in the order in which users ask for them through ``Let us know''.
\item \textbf{Desktop apps.} A signed Mac app, built from the same source, offered from the program's download page with its own checksum file. A signed Windows app will follow after testing.
\item \textbf{bg-NN.} The paper that describes the bg-NN has been submitted~\cite{bgnn_weights,valtiner_bgnn}. The weights are meant as a base network that others may train further, for example on measured spectra or for one class of materials; their licence allows this for non-commercial use. Loading new versions of the weights from Zenodo, when the user asks for it, is planned.
\item \textbf{RSF tables computed with SESSA}, as a further choice beside Scofield's and Wagner's factors.
\end{itemize}

Requests for file formats and features are welcome through ``Let us know'' at the foot of the program's window, or by e-mail to \texttt{devteam@osae.at}.

\section*{Acknowledgements}
\noindent{}The author thanks Kai Schwenzfeier, Richard van Nieuwenhoven and the data science team at TU Wien for helpful discussions and suggestions, and Florian Altmann, Markus Ostermann and Alper Celebi for testing the program.

\textbf{Funding.} This work received no specific grant from any funding agency.

\textbf{Use of AI.} Claude (Anthropic) was used under the author's guidance to support drafting and editing this paper, and to check its claims against the source code and its references against their DOIs. It was also used to run and evaluate the comparison of AI models in \S\ref{sec:example}, which includes Claude models. The program was developed with AI coding assistants under the author's direction. The author decided the direction of the text, read it word for word, and takes full responsibility for the content.

\appendix
\section{File formats in detail}
\label{app:formats}
The program reads PHI spectra (\code{.spe}, \code{.pro}, \code{.ang}, \code{.lin}), PHI images (\code{.sxi}, \code{.pho}), VAMAS files (ISO~14976~\cite{dench1988vamas}; \code{.vms}, or recognised by their first line), SPECS Prodigy exports (\code{.xy}, recognised by their first line) and plain-text spectra with two columns, binding energy and intensity (\code{.txt}, \code{.csv}, \code{.dat}, \code{.xy}). A plain-text file holds one spectrum. A file is refused, with the reason, when the program finds more than one region in it: by region headers, by energies that run back, or by a jump of more than \SI{5}{\electronvolt} and 20 steps. Two spectra that follow each other more closely are not noticed. A file is also refused when a header field that the program knows, as Scienta exports write it, says that its energies are kinetic; otherwise a kinetic-energy column is read as binding energy, without a message. Seven text exports of a Scienta R3000 analyser~\cite{pynxtools_xps} were read, and the energy and intensity of every point agree with the file.

From a SPECS Prodigy export the program reads each cycle of each region as one spectrum and averages the scans of a cycle. Regions that do not run over energy, regions of other methods or scan modes, and empty regions are left out and named; a file with separate detector channels is refused. A transmission column is kept but not applied. This reader has been tested with example files from one instrument, none of them with kinetic energies; such energies are converted as described below for VAMAS files.

From a VAMAS file the program reads spectra (experiment modes NORM and SDP, and MAP when all its spectra have the same map position; scan modes REGULAR and IRREGULAR); any other mode is refused by name. Each block becomes one spectrum; a depth profile in SDP mode is not joined into a series. A kinetic-energy axis is converted to binding energy as $\mathrm{BE} = h\nu - \mathrm{KE}$, with the photon energy the file states; an analyser work function stated in the file is recorded and shown as stated, not applied. This reading has been checked on exports from three makers: seven files of a PHI VersaProbe~III, 59 of a Scienta Omicron ESCA+~\cite{pruessner_data} and two of a Kratos AXIS Ultra DLD~\cite{radnik_data}, the last exported by CasaXPS. The energy and intensity of every point agree with a separate reading of the file or, for PHI, with the instrument's own \code{.spe} file. Counts are divided by the dwell time and the number of sweeps, which is right when a file holds the sum of its sweeps; the Kratos files (2 or 5 sweeps) do not state this, but their whole numbers and their noise speak for it. VAMAS exports from further makers have not been checked.

For each spectrum the loader returns the acquisition parameters the file states (source, photon energy, power, spot, pass energy, step, dwell, sweeps, angles, charge compensation, date, instrument) and lists what it does \textbf{not} state as \code{absent}, so that a report says ``not recorded'' instead of a typical value. For a VAMAS file, source, photon energy, analyser mode and date are taken from the first block; power, spot size and take-off angle are not carried into the record and are listed as absent even when the file states them. Two values are filled in and marked as such. The photon energy, which the fit needs to convert between binding and kinetic energy: when the file does not state it, and for every plain-text file, whose header is not read for it, the Al~K$\alpha$ value is used and marked as assumed, and quantification asks for the X-ray source; a VAMAS block on a kinetic-energy axis without a photon energy is refused. The take-off angle: \SI{45}{\degree} is entered and marked as a default when the header of a PHI VersaProbe~III file shows a source--analyser angle and a stage tilt of \SI{45}{\degree}; otherwise it stays absent, and when the file has an acquisition header the reason is flagged; an angle-resolved file gives its own angles.

\par\penalty0\relax\ifdim\dimexpr\pagegoal-\pagetotal\relax<15\baselineskip\newpage\fi
\section{Installation and connections in detail}
\label{app:connections}
\begin{longtable}{>{\raggedright\arraybackslash}p{0.12\textwidth}>{\raggedright\arraybackslash}p{0.78\textwidth}}
\toprule
 & \textbf{Docker version} \\
\midrule
\endhead
for & Linux and every other platform; servers; scripting and agents \\
platforms & any system with Docker (amd64 or arm64) and Compose~v2, built locally from the source \\
contains & the program and its libraries in one locally built image; the browser is the window \\
data & one mounted volume (\code{/data}); the SESSA service keeps its queue and spectra in two Docker volumes of its own \\
connection & published on 127.0.0.1 only \\
integrity & base images pinned by digest; Python libraries pinned to exact versions \\
\bottomrule
\end{longtable}

\textbf{Before the user agrees.} The program does not check for updates. At first start it asks before it loads the computed reference spectra from TU Wien Research Data, or fetches the abstracts of 385 papers of its literature pack from Crossref. Only after a yes does it contact them, and it sends only the record's identifier and file names, or DOIs, and, as any web request does, the machine's address and the program's name. It also looks for an Ollama server on the same computer; by default this request does not leave the machine. Two settings in the environment can make the program contact another computer by itself: \code{XPS_OLLAMA_HOSTS}, which names other addresses for Ollama, and \code{AEOWL_SESSA_API_URL}, which names a SESSA job service. That service is asked whether it is ready; it gets a simulation, with the description of the sample, only when the user presses Run or an agent calls \code{xps_simulate} with \texttt{run: true}.

\textbf{After a yes.} The program asks the record for the reference spectra and, once the record is public, downloads the files and checks them against the record's list of checksums. For the abstracts, each start asks Crossref for those still missing. Either answer can be changed later in the Setup. Other requests follow from what the user sets up or asks for, for example the look-up of a paper by its DOI, a draft sent to Zenodo, or a hosted model for the assistant.

\textbf{The assistant's model.} A message to the assistant goes, with the fit on screen and notes from the program's reference data, to the model it uses. Unless the user names a model, this is one that the program recommends, if Ollama has it, and otherwise the first model that Ollama lists; this can be a cloud model, and the program then marks it as hosted. A hosted model whose access is given in the environment is used without a further question when Ollama does not answer, offers no model or does not have the named one, and always when the environment names its provider (\code{XPS_LLM}). For confidential work, the messages stay on the user's computer for certain only when \code{XPS_LLM=ollama} and \code{XPS_LLM_MODEL}, with the name of a model stored on that computer, are both set and \code{XPS_OLLAMA_HOSTS} names no other computer.

\section{The energy-scale check compared with ISO~15472}
\label{app:iso15472}
How far the check lies from a full implementation of the standard was worked out against its second edition, of 2010~\cite{iso15472_2010}; the summary describes the first, of 2001. Nothing in this comparison is measured: the peak positions come from made-up spectra, 1500 noisy spectra per peak, located by the released program itself, and everything else is exact arithmetic on the standard's equations. The comparison was made for this paper; its calculation is not part of the release.

The eleven reference energies are the same in both editions; the second edition revised only the peak-location clause. The check fits a parabola through the points around the maximum at or above \SI{85}{\percent} of it (default), or takes the positions the analyst gives. Compared with the standard's peak-location rule (clause~5.8.1.2), the parabola moves Au~4f$_{7/2}$, Ag~3d$_{5/2}$ and Cu~2p$_{3/2}$ by at most 2.5~meV on average, and Cu~L$_3$VV with unmonochromated Al~K$\alpha$ by $+7.5$~meV, with a spread of 6.0~meV over the spectra; the comparison covers monochromated and unmonochromated Al~K$\alpha$, Ag~3d$_{5/2}$ only with monochromated Al~K$\alpha$, and not Mg~K$\alpha$. The offset and scale algebra is the standard's; through the peak positions, the offset given by the two-point line shifts by at most about 2.7~meV on average between 0 and 1040~eV (with monochromated Al~K$\alpha$, from $-0.4$~meV at 0~eV to $-2.7$~meV at 1040~eV).

The two uncertainties are different quantities: the check's $\pm$ is one standard deviation of the mean of the repeats, the standard's $U_{95}$ a 95\,\% value for later measurements anywhere on the scale. For seven repeats, $\sigma_\mathrm{R} = 0.02$~eV, a tolerance $\delta = 0.1$~eV and a linearity residual of 0.02~eV, they are $\pm 0.0076$~eV and 0.057~eV, a factor of 7.6 (6.9 for a straight scale); $U_{95}$ is taken there for two measurements, since the standard allows a single one only when $\sigma_\mathrm{R} < \delta/8$ (clause~5.10.2).

The verdicts differ most. In the same case, with an uncorrected scale and no drift, the standard accepts offsets up to 0.043~eV at the two calibration peaks, and less elsewhere in the energy range, while the check lists every offset up to $\delta = 0.1$~eV as ``within''. For a better instrument, $\sigma_\mathrm{R} = 0.01$~eV, a single measurement is allowed: $U_{95}$ is then 0.044~eV, 11.7 times the check's $\pm$, and the standard accepts offsets up to 0.056~eV at the two calibration peaks. The check warns when $\delta$ is not greater than $4\sigma_\mathrm{R}$, with $\sigma_\mathrm{R}$ pooled over the peaks; there the standard asks for a larger tolerance or a smaller $\sigma_\mathrm{R}$ (clause~5.8.5), with $\sigma_\mathrm{R}$ the largest of the peaks. The check's ``within'' is thus wider than the standard's acceptance for a scale used without correction.

Run end to end on eleven made-up calibration cases, the program and the standard agree in nine, two of them close to the limit; in the other two, the program lists the offsets as ``within'' where the standard asks for a correction of the energy scale first.

\section{\texorpdfstring{The runs with several AI models}{The runs with several AI models}}
\label{app:agents}
Table~\ref{tab:agentruns} lists the twelve runs of the first task in \S\ref{sec:example}. The numbers come from the fits and compositions stored by the program, not from the models' own reports. The known values count the whole lines. The program counts a line only inside its fit window; counted in this way, they are C 23.00, Ti 21.70 and O 55.30~at.\%, with O/Ti 2.549, and the ten runs lie within about 0.6~at.\% of them. The runs with OpenAI and Mistral models were started from the command line, ran without a person and had a limit of 15 minutes; those with Anthropic and Google models ran in the providers' apps. The thinking level was medium for the Anthropic and OpenAI models and high for the other two. All models were hosted by their providers. In the logs of eleven runs, no model opened the result of another; the log of the Gemini run was not read. Two larger Mistral models could not be started. The prompt and the reports are not part of the release.

\addtocounter{table}{-1}{\small\setlength{\LTcapwidth}{\textwidth}
\begin{longtable}{@{}>{\raggedright\arraybackslash}p{0.25\textwidth}>{\raggedright\arraybackslash}p{0.13\textwidth}>{\raggedright\arraybackslash}p{0.13\textwidth}>{\raggedright\arraybackslash}p{0.13\textwidth}>{\raggedright\arraybackslash}p{0.155\textwidth}>{\raggedright\arraybackslash}p{0.06\textwidth}@{}}
\caption{The twelve runs on the synthetic TiO$_2$ example. The $\pm$ is one standard deviation from the counting statistics of the fit; it leaves out the counting error of the background (\S\ref{sec:limits}), the choice of the model and any error of the Scofield factors. O is the sum of two rounded values, so its last digit can be off by one.}
\label{tab:agentruns}\\
\toprule
\textbf{Model} & \textbf{C (at.\%)} & \textbf{Ti (at.\%)} & \textbf{O (at.\%)} & \textbf{O/Ti} & \textbf{Note} \\
\midrule
\endfirsthead
\toprule
\textbf{Model} & \textbf{C (at.\%)} & \textbf{Ti (at.\%)} & \textbf{O (at.\%)} & \textbf{O/Ti} & \textbf{Note} \\
\midrule
\endhead
\bottomrule
\endlastfoot
Known values & 22.89 & 21.83 & 55.28 & 2.532 &  \\\addlinespace
Claude Haiku 5.5 & 22.37 $\pm$ 0.18 & 22.04 $\pm$ 0.10 & 55.60 $\pm$ 0.16 & 2.522 $\pm$ 0.015 &  \\\addlinespace
Claude Sonnet 5.6 & 22.42 $\pm$ 0.18 & 22.06 $\pm$ 0.08 & 55.53 $\pm$ 0.15 & 2.517 $\pm$ 0.011 &  \\\addlinespace
Claude Opus 5.6 & 22.42 $\pm$ 0.18 & 22.06 $\pm$ 0.08 & 55.53 $\pm$ 0.15 & 2.517 $\pm$ 0.011 &  \\\addlinespace
Claude Fable 5.2 & 22.42 $\pm$ 0.18 & 22.06 $\pm$ 0.08 & 55.53 $\pm$ 0.15 & 2.517 $\pm$ 0.011 & a \\\addlinespace
GPT 5.6 Luna & 23.19 $\pm$ 0.19 & 21.03 $\pm$ 0.22 & 55.79 $\pm$ 0.21 & 2.653 $\pm$ 0.034 & b \\\addlinespace
GPT 6 Luna & 22.43 $\pm$ 0.18 & 22.02 $\pm$ 0.10 & 55.55 $\pm$ 0.16 & 2.522 $\pm$ 0.015 &  \\\addlinespace
GPT 6 Sol & 21.82 $\pm$ 0.43 & 21.34 $\pm$ 0.28 & 56.84 $\pm$ 0.42 & 2.664 $\pm$ 0.046 & c \\\addlinespace
GPT 6.2 Sol & 22.42 $\pm$ 0.18 & 22.06 $\pm$ 0.08 & 55.51 $\pm$ 0.15 & 2.517 $\pm$ 0.011 &  \\\addlinespace
GPT 6.2 Astra & 22.42 $\pm$ 0.18 & 22.07 $\pm$ 0.08 & 55.51 $\pm$ 0.15 & 2.515 $\pm$ 0.011 &  \\\addlinespace
GPT 6.3 Astra & 22.42 $\pm$ 0.18 & 22.06 $\pm$ 0.08 & 55.53 $\pm$ 0.15 & 2.517 $\pm$ 0.011 &  \\\addlinespace
Gemini Carbon (High) & 22.42 $\pm$ 0.18 & 22.06 $\pm$ 0.08 & 55.53 $\pm$ 0.15 & 2.517 $\pm$ 0.011 & d \\\addlinespace
Mistral 5 Nano (Preview) & 22.45 $\pm$ 0.18 & 21.94 $\pm$ 0.10 & 55.60 $\pm$ 0.16 & 2.534 $\pm$ 0.013 & e \\\addlinespace
\end{longtable}}

Notes: (a)~The session began with Claude Opus 5.6, which read the prompt and the first lines of the file; its first two calls to the program were stopped before they ran. Every result is from Claude Fable 5.2. (b)~Used other fit windows than the file names, among them 452 to \SI{468}{\electronvolt} instead of 452 to \SI{470}{\electronvolt} for Ti~2p. (c)~Fitted the background together with the peaks, with a fixed Ti~2p splitting; the model reported that a structure was left in the Ti residual. (d)~Name as given in the app and in the model's report. (e)~Third start: the service refused the first, and the second had no access to the program's tools and gave no numbers.

\end{document}